\ifdefined\BuildPRD
  \documentclass[aps,prd,reprint,superscriptaddress,amsmath,amssymb,nofootinbib]{revtex4-2}
\else
  \documentclass[twocolumn,epjc3]{svjour3}
  \usepackage[numbers,sort&compress]{natbib}
  \usepackage{amsmath,amssymb}
\fi
\usepackage[english]{babel}
\usepackage{lmodern}
\usepackage{microtype}
\usepackage{graphicx,booktabs,bm,url}
\usepackage[hidelinks]{hyperref}
\hypersetup{pdftitle={Separating Standard Model tension from measurement consistency in R(D) and R(D*)},pdfauthor={Raoul Serao and Antonio Capolupo}}
\newcommand{\RD}{R(D)}
\newcommand{\RDS}{R(D^*)}
\ifdefined\BuildPRD
  \newcommand{\appref}[1]{Appendix~\ref{#1}}
\else
  \newcommand{\appref}[1]{\ref{#1}}
\fi
\newcommand{\trans}{^{\mathsf T}}
\newcommand{\vmu}{\bm\mu}
\newcommand{\muh}{\widehat{\bm\mu}}
\newcommand{\smref}{\bm s}
\newcommand{\Qint}{Q_{\rm int}}
\newcommand{\Qwithin}{Q_{\rm within}}
\newcommand{\Qtag}{Q_{\rm tag}}
\newcommand{\ZS}{Z_{\rm SM}}
\newcommand{\papertitle}{Separating Standard Model tension from measurement consistency in $R(D)$ and $R(D^*)$}
\newcommand{\paperabstract}{BaBar’s preliminary semileptonic-tag analysis gives lower values of both \(R(D)\) and \(R(D^*)\) than its earlier hadronic-tag analysis. Including the new results brings the world averages closer to the Standard Model predictions, although the two BaBar determinations are difficult to reconcile within their quoted uncertainties.
We use the public ICHEP 2026 inputs to determine how much of this disagreement can be attributed to the two BaBar tags and how much depends on the systematic uncertainties the two tags may share. The difference between the tags accounts for 18.00 units of residual chi-square on two degrees of freedom. The remaining contrasts give $p=0.59$ within collaborations and $p=0.24$ between them. We then vary the systematic correlations between the tags over the full range allowed by their reported marginal errors. Assuming independent tag statistics, the largest local probability of the observed difference is about $2.2\times10^{-3}$ across the two reported choices of within-tag statistical correlation. The shifts in the two rates are nearly equal when expressed as fractions of their Standard Model values. In a fit to a left-handed charged current, including the preliminary tag lowers the preferred rate enhancement from $13.6\%$ to $6.4\%$. Both models of additional experimental dispersion considered here give intervals that include the Standard Model normalization.}
\begin{document}
\ifdefined\BuildPRD
  \title{\papertitle}
  \author{Raoul Serao}
  \email{r.serao@ssmeridionale.it}
  \affiliation{Scuola Superiore Meridionale, Naples, Italy}
  \affiliation{INFN, Sezione di Napoli, Naples, Italy}
  \author{Antonio Capolupo}
  \email{capolupo@sa.infn.it}
  \affiliation{Dipartimento di Fisica ``E. R. Caianiello'', Universit\`a degli Studi di Salerno, 84084 Fisciano, Italy}
  \affiliation{INFN, Gruppo Collegato di Salerno, Sezione di Napoli, 84084 Fisciano, Italy}
  \author{Gabriele Pisacane}
  \email{gpisacane@unisa.it}
  \affiliation{Dipartimento di Fisica ``E. R. Caianiello'', Universit\`a degli Studi di Salerno, 84084 Fisciano, Italy}
  \affiliation{INFN, Gruppo Collegato di Salerno, Sezione di Napoli, 84084 Fisciano, Italy}
  \begin{abstract}\paperabstract\end{abstract}
  \maketitle

\else
\journalname{The European Physical Journal C}
\title{\papertitle}
\titlerunning{Measurement consistency in $R(D)$ and $R(D^*)$}

\author{
	Raoul Serao\thanksref{ssm,napoli,contact1}
	\and
	Antonio Capolupo\thanksref{salerno,infnsa,contact2}
	\and
	Gabriele Pisacane\thanksref{salerno,infnsa,contact3}
}

\authorrunning{R. Serao, A. Capolupo and G. Pisacane}

\institute{
	Scuola Superiore Meridionale, Naples, Italy
	\hypertarget{ssm}{}\label{ssm}
	\and
	INFN, Sezione di Napoli, Naples, Italy
	\hypertarget{napoli}{}\label{napoli}
	\and
	Dipartimento di Fisica ``E. R. Caianiello'',
	Universit\`a degli Studi di Salerno, 84084 Fisciano, Italy
	\hypertarget{salerno}{}\label{salerno}
	\and
	INFN, Gruppo Collegato di Salerno, Sezione di Napoli,
	84084 Fisciano, Italy
	\hypertarget{infnsa}{}\label{infnsa}
}
\thankstext{contact1}{Electronic address:
	\href{mailto:r.serao@ssmeridionale.it}{r.serao@ssmeridionale.it}}
	
\thankstext{contact2}{Electronic address:
	\href{mailto:capolupo@sa.infn.it}{capolupo@sa.infn.it}}

\thankstext{contact3}{Electronic address:
	\href{mailto:gpisacane@unisa.it}{gpisacane@unisa.it}}

\date{}
\maketitle

  \begin{abstract}\paperabstract\end{abstract}
\fi

\section{Introduction}\label{sec:intro}
The ratios
\begin{equation}
 R(D^{(*)})=\frac{\mathcal B(\bar B\to D^{(*)}\tau^-\bar\nu_\tau)}{\mathcal B(\bar B\to D^{(*)}\ell^-\bar\nu_\ell)},\qquad \ell=e,\mu,
 \label{eq:rates}
\end{equation}
compare two ways for the same $B$ meson to decay, one with a $\tau$ lepton and the other with an electron or a muon. The leading dependence on $|V_{cb}|$ cancels in each ratio. What remains depends on the lepton masses and on the form factors for producing the charmed meson~\cite{BigiGambino2016,Bernlochner2017,Bordone2020,Bernlochner2022,Bazavov2022,HarrisonDavies2024}. Measuring both channels tests whether a departure from the Standard Model (SM) follows the pattern expected from a particular charged-current interaction~\cite{Fajfer2012a,Tanaka2013,Sakaki2013,Murgui2019,Iguro2024}.

In its hadronic-tag analysis, BaBar found both ratios above their SM values~\cite{BaBarLees2012,BaBar2013}. Since then, Belle, Belle~II and LHCb have measured these decays with several reconstruction methods~\cite{Belle2015,Belle2018,BelleCaria2020,BelleIIAdachi2025,LHCbAaij2023,LHCb2023b,LHCbAaij2025,BernlochnerReview2022}. BaBar has also revisited its own data, this time identifying the companion $B$ meson through a semileptonic decay. This gives an essentially disjoint event sample~\cite{BaBarPreliminary2026,Robertson2026}. Its preliminary central values are lower in both channels.

The Heavy Flavor Averaging Group (HFLAV) illustrates the consequence in its ICHEP 2026 release~\cite{HFLAV2026}. Including the new BaBar pair reduces the two-rate discrepancy with the SM from $3.73\sigma$ to $2.00\sigma$, but also lowers the probability for a common pair of rates from 28\% to 1\%. The role of BaBar in the poor fit was already recognized by Grillo and Rotondo~\cite{GrilloRotondo2026}. BaBar subsequently quoted a direct compatibility of about $1.4\times10^{-4}$ between its two tags, with a reassessment of the systematic errors in progress~\cite{Rotondo2026}. For an interpretation in terms of short-distance physics, the question is how much that conclusion could change if the two measurements share more, or less, systematic uncertainty than assumed.

We address this question in two steps. We first separate the tag difference from all other experimental contrasts, retaining the published correlations between experiments. The rest of the fit shows little sign of disagreement. We then hold the statistical errors and each tag's systematic covariance fixed and choose the cross-tag correlation that makes the observations most compatible. Even that choice gives a local probability below $0.22\%$ for either reported statistical correlation. This bound quantifies what changing the correlations alone can accomplish before the final BaBar errors are known.

The tag choice also affects what one infers about the decay amplitude. Relative to the SM rates, the hadronic-minus-semileptonic shifts are about $42\%$ in each channel. They therefore point almost along the direction selected by an additional left-handed vector current. Adding the new tag lowers the preferred enhancement of the combined rates from $13.6\%$ to $6.4\%$. We examine how precisely that enhancement can be inferred when some experimental dispersion may be missing from the quoted errors.

Section~\ref{sec:fit} reconstructs the two HFLAV fits. Section~\ref{sec:local} isolates the tag difference and derives its largest allowed probability. Section~\ref{sec:vector} follows the effect into the vector-current fit and compares several SM predictions. Section~\ref{sec:disp} constructs confidence intervals with an unknown dispersion scale. The appendices give the derivations and the numerical checks.

\section{Experimental inputs and reference fits}\label{sec:fit}
We use the HFLAV release dated 1 August 2026. The nominal sample comprises ten analyses and 17 scalar measurements. It includes preliminary Belle~II inputs. The augmented sample adds the two semileptonic-tag BaBar measurements to these same observations. We use the original-value, fixed-covariance first stage of the publicly documented combination~\cite{HFLAVNominalLog,HFLAVAugmentedLog,BaBarPreliminaryInput}. The later stage recenters the input values to determine uncertainties. The observed residuals used here belong to the first stage. For comparison, the November DISCRETE presentation quotes a combination that also includes $P_\tau(D^*)$. Its quoted SM discrepancy moved from $3.4\sigma$ to $1.8\sigma$ with the preliminary tag and its fit probability fell from 43\% to 3\%~\cite{Rotondo2026}. We use the ICHEP two-rate fit throughout, for which the component-level inputs and fit logs are public.

Let $y$ be the vector of reported measurements, $\vmu=(\RD,\RDS)\trans$ their common physical values, and $A$ the matrix selecting the appropriate observable in each row. As in the combination, charged and neutral modes are mapped to a common pair. We model the public summaries as $y\sim\mathcal N(A\vmu,V)$ with positive-definite covariance $V$. Within a given analysis, the statistical component and each systematic component $j$ contribute a matrix $\operatorname{diag}(e_j)\,r_j\,\operatorname{diag}(e_j)$, where $e_j$ and $r_j$ are the reported errors and correlations. Between analyses we retain the HFLAV maps for shared sources, including form factors, excited-charm backgrounds and $\tau$ branching fractions. For a mapped source the operational prescription averages the available within-source coefficients for a given pair of observables, using the single available value when appropriate. The code and the two complete covariance matrices accompany the paper.

The generalized least-squares estimator and its covariance are~\cite{Valassi2003}
\begin{equation}
 C=(A\trans V^{-1}A)^{-1},\qquad \muh=C A\trans V^{-1}y.
 \label{eq:gls}
\end{equation}
At fixed $V$ the rate likelihood has the exact decomposition
\begin{align}
 Q(\vmu)&=\Qint+(\muh-\vmu)\trans C^{-1}(\muh-\vmu),\label{eq:splitmean}\\
 \Qint&=(y-A\muh)\trans V^{-1}(y-A\muh).\nonumber
\end{align}
The residual $\Qint$ follows $\chi^2_{n-2}$ under the common-rate hypothesis. It is independent of $\muh$ in the Gaussian model. Hence changing the common theoretical pair affects only the second term. The first term measures agreement around the best possible common pair~\cite{MaltoniSchwetz2003}.

\begin{table*}[t]
\caption{Reconstructed first-stage HFLAV averages. Errors are marginal experimental standard deviations. $\rho_{\rm exp}$ is the fitted correlation, $p_{\rm int}$ tests a common pair of rates, and $Z_{\rm SM}$ uses the reference in Eq.~\eqref{eq:sm}. The nominal and augmented rows share all observations apart from the new BaBar pair.}\label{tab:base}
\centering\begin{tabular}{lcccccc}
\toprule
Sample & $R(D)$ & $R(D^*)$ & $\rho_{\rm exp}$ & $Q_{\rm int}/\nu$ & $p_{\rm int}$ & $Z_{\rm SM}$\\
\midrule
Nominal & $0.3590\pm0.0240$ & $0.2798\pm0.0107$ & $-0.371$ & $17.656/15$ & 0.2812 & 3.730\\
Augmented & $0.3369\pm0.0223$ & $0.2619\pm0.0095$ & $-0.506$ & $33.406/17$ & 0.0100 & 1.997\\
\bottomrule
\end{tabular}

\end{table*}

Our primary SM reference uses $R(D)=0.296\pm0.004$ and $R(D^*)=0.254\pm0.005$~\cite{HFLAV2026}. The vector $\smref$ collects the two central values. We treat this reference as an independent Gaussian auxiliary estimate with diagonal covariance $C_{\rm th}$. With $\Phi$ the standard normal cumulative distribution function, our conventions are
\begin{align}
 Q_{\rm SM}&=(\muh-\smref)\trans(C+C_{\rm th})^{-1}(\muh-\smref),\label{eq:sm}\\
 p_{\rm SM}&=\Pr(\chi^2_2\geq Q_{\rm SM}),\qquad
 \ZS=\Phi^{-1}(1-p_{\rm SM}/2).\nonumber
\end{align}
Table~\ref{tab:base} reproduces both public combinations to the displayed precision. Adding the new pair takes the discrepancy from $3.73\sigma$ to $2.00\sigma$, while the internal fit probability falls from 0.281 to 0.010. The discrepancy and the fit probability answer different questions and use different degrees of freedom.

\section{Where the measurements disagree}\label{sec:local}
\subsection{Orthogonal experimental contrasts}
Let $B$ have one column for each observable within each of the four collaborations. Here $B$ has rank eight and its column space contains that of $A$. Fitting eight free rates gives the within-collaboration residual
\begin{equation}
 \Qwithin=\min_{b}(y-Bb)\trans V^{-1}(y-Bb).
 \label{eq:within}
\end{equation}
The difference $Q_{\rm between}=\Qint-\Qwithin$ then tests the six restrictions imposed by a single common pair. This nested fit retains every cross-collaboration covariance in $V$.

In $(\RD,\RDS)$ order the BaBar hadronic and preliminary semileptonic tags give $(0.440,0.332)$ and $(0.316,0.226)$, respectively. Let $L$ select their ordered difference. The associated contrast and its covariance are
\begin{align}
 d&=Ly=(0.124,0.106)\trans,\nonumber\\
 S_\Delta&=LVL\trans=V_{aa}+V_{bb}-V_{ab}-V_{ba},\label{eq:contrast}\\
 \Qtag&=d\trans S_\Delta^{-1}d.\nonumber
\end{align}
Here $a$ and $b$ label the two tags. The operational covariance yields $\sigma_{\Delta D}=0.0963$, $\sigma_{\Delta D^*}=0.0388$ and correlation $-0.534$. Both differences are positive. Their negative correlation makes the simultaneous increase more costly than either marginal pull alone suggests.

Since $LB=0$, the tag contrast lies wholly in the within-collaboration residual space. Table~\ref{tab:split} gives the three contributions. Their orthogonality follows by whitening the observations with $V^{-1/2}$ and projecting onto nested subspaces, as shown in \appref{app:proof}. Under a Gaussian common-rate model, these contributions are independent chi-squared variables with the stated degrees of freedom. The other within-collaboration contrasts have been orthogonalized against $d$, which matters when different analyses share systematics.

\begin{table}[t]
\caption{Exact decomposition of the augmented-sample residual. The BaBar row is the local two-tag test.}\label{tab:split}
\centering\small\setlength{\tabcolsep}{3.6pt}\begin{tabular}{lrrr}
\toprule
Component & $Q$ & d.o.f. & $p$\\
\midrule
BaBar tag difference & 17.998 & 2 & $1.24\times10^{-4}$\\
Other within collaborations & 7.478 & 9 & 0.5874\\
Between collaborations & 7.929 & 6 & 0.2433\\
Total & 33.406 & 17 & 0.0100\\
\bottomrule
\end{tabular}

\end{table}

The two tags account for 18.00 of the 33.41 residual units. The other within-collaboration contrasts and the six restrictions between collaborations give ordinary tail probabilities of 0.587 and 0.243. Allowing each collaboration its own pair of means leaves $\Qwithin=25.477$ on 11 degrees of freedom ($p=0.00776$). In the nominal sample the corresponding result is 7.717 on nine degrees of freedom ($p=0.563$). This comparison locates the poor internal fit without invoking an SM prediction or assigning a bias to either measurement.

\subsection{How far can the systematic correlation move the tag probability?}
Unknown systematic correlations can change both measurement weights and goodness of fit~\cite{ValassiChierici2014,CanoneroCowan2025}. Here we ask for the covariance that gives the largest probability to the observed two-channel difference. The event selections are statistically independent to the precision specified by BaBar~\cite{BaBarPreliminary2026,Robertson2026}. Denote their statistical covariance matrices by $T_a,T_b$ and their marginal systematic matrices by $S_a,S_b$. We hold all four matrices fixed and allow the systematic cross block $X$ to vary subject only to
\begin{equation}
 \begin{pmatrix}S_a&X\\X\trans&S_b\end{pmatrix}\succeq 0.
 \label{eq:psd}
\end{equation}
This allows any systematic cross-correlation compatible with the errors on each tag. For this two-tag test, the covariance of the difference becomes
\begin{equation}
 D(X)=T_a+T_b+S_a+S_b-X-X\trans.
 \label{eq:diffcov}
\end{equation}
For each admissible $X$, $d\trans D(X)^{-1}d$ has a $\chi^2_2$ null distribution. The largest of the corresponding tail probabilities is a conservative local $p$-value for unknown $X$, since it bounds the probability computed at the true $X$ on every realization. \appref{app:proof} gives the extremization and a numerical certificate of its sharpness for the observed pair.

With the HFLAV within-tag statistical correlation $-0.94$ for the preliminary measurement, the minimum statistic is 12.408 and the largest local probability is $2.02\times10^{-3}$. Replacing that one correlation by $-0.92$, the value in the BaBar presentation, gives 12.282 and $2.15\times10^{-3}$. The HFLAV prescription itself gives $1.24\times10^{-4}$ in Table~\ref{tab:split}, close to the direct comparison reported by BaBar~\cite{Rotondo2026}. The freedom to reassign cross-tag systematic correlations can weaken the discrepancy, but it does not bring the two measurements into agreement at the one-percent level. A revision of a central value, of a marginal error, or of the Gaussian approximation could change this conclusion. The probability refers to this specific tag comparison, singled out by earlier public discussions. \appref{app:checks} reports the separate calibration for searching over all groups.

\begin{figure*}[t]
\centering\includegraphics[width=.94\textwidth]{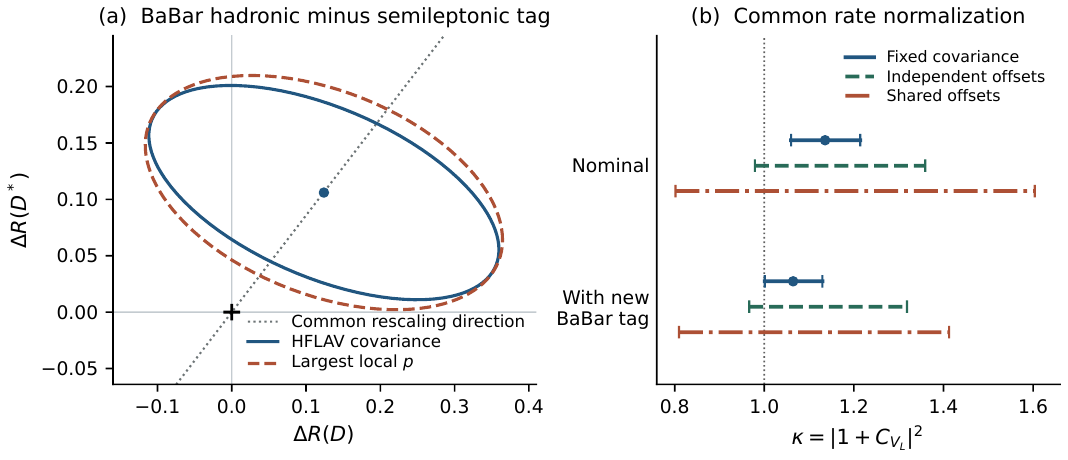}
\caption{Left, the BaBar tag difference (dot) and the equal-rate point (cross). Both contours use the 95\% two-dimensional chi-square threshold. The solid curve uses the HFLAV covariance. The dashed curve illustrates the admissible covariance that maximizes the local probability for these observations. The dotted line is parallel to the SM rate vector. Right, the common vector multiplier for the nominal and augmented samples. Dots give the fixed-covariance minima. The fixed intervals invert the two-rate pivot at 95\%. The other intervals project over an independent or collaboration-shared dispersion scale with a coverage bound of 95.06\% under the indicated Gaussian model. The vertical line marks the SM value.}\label{fig:tag}
\end{figure*}

\section{A left-handed charged-current fit}\label{sec:vector}
Suppose that an additional left-handed vector interaction changes only $b\to c\tau\bar\nu_\tau$, with a left-handed neutrino. In the convention where the SM amplitude has unit coefficient, both semitauonic rates acquire the same factor~\cite{Tanaka2013,Iguro2024}
\begin{equation}
 \kappa=|1+C_{V_L}|^2,\qquad \vmu=\kappa\smref_{\rm true},\qquad \kappa\geq0.
 \label{eq:kappa}
\end{equation}
The light-lepton denominators and the normalized kinematic distributions are unchanged by this interaction. This makes its rate constraint particularly well defined for measurements extracted with SM signal shapes. The two integrated rates constrain $|1+C_{V_L}|$ and leave its phase undetermined.

To propagate theory errors we profile the common true SM pair treating $\smref$ as an auxiliary measurement. At fixed $V$ the resulting objective, up to a parameter-independent term, is
\begin{equation}
 G_0(\kappa)=(\muh-\kappa\smref)\trans(C+\kappa^2C_{\rm th})^{-1}(\muh-\kappa\smref).
 \label{eq:vector}
\end{equation}
It follows by minimizing the sum of the experimental and auxiliary Gaussian quadratics over $\smref_{\rm true}$. The joint covariance of those two observed vectors is fixed before profiling. We use $G_{\min}$ to describe the residual distance of the two fitted rates from the vector line. At a \emph{specified true} $\kappa$, $G_0(\kappa)$ is an exact two-degree-of-freedom pivot in the stated Gaussian model.

\begin{table}[t]
\caption{Fixed-covariance vector fits with the same non-BaBar experiments. Each row retains the indicated BaBar tags. $G_{\min}$ is the minimized two-rate objective in Eq.~\eqref{eq:vector}.}\label{tab:vector}
\centering\small\begin{tabular}{lrrrr}
\toprule
BaBar input & $p_{\rm int}$ & $Z_{\rm SM}$ & $\widehat\kappa$ & $G_{\min}$\\
\midrule
Neither tag & 61.2\% & 2.79 & 1.109 & 0.98\\
Hadronic only & 28.1\% & 3.73 & 1.136 & 1.06\\
Semileptonic only & 10.7\% & 1.31 & 1.044 & 1.08\\
Both tags & 1.0\% & 2.00 & 1.064 & 1.08\\
\bottomrule
\end{tabular}

\end{table}

The four fits in Table~\ref{tab:vector} distinguish the effect of the individual tags. With the earlier tag the preferred enhancement of the semitauonic rates is 13.6\%. With the preliminary tag alone it is 4.4\%, and with both tags it is 6.4\%. In each sample $G_{\min}$ is close to one. The tag choice mainly moves the inferred common normalization. Indeed the measured differences divided by the SM central values are $0.419$ in the $D$ channel and $0.417$ in the $D^*$ channel, as illustrated in Fig.~\ref{fig:tag}. This alignment of the two central-value shifts leaves open the physical origin of the tag disagreement. A single physical interaction acts on both measurements in the same way.

\subsection{Dependence on the SM input}
We repeat the calculation with the joint heavy-quark effective theory (HQET) fit of Bernlochner \emph{et al.}~\cite{Bernlochner2022}. Its first scenario in Table~VIII gives $(0.288\pm0.004,0.249\pm0.001)$ and correlation $0.121$, which we retain. This choice uses the errors within that particular fit scenario. For the $N_f=2+1$ lattice inputs of the Flavour Lattice Averaging Group (FLAG) we use $(0.2938\pm0.0054,0.2582\pm0.0051)$~\cite{FLAG2024}. Two illustrative mixed-flavor choices keep that $R(D)$ and use either FLAG's evaluation $R(D^*)=0.275(15)$ for $N_f=2+1+1$ or HPQCD's directly reported $0.273(15)$~\cite{FLAG2024,HarrisonDavies2024}. We set the internal theory correlation to zero for the three illustrative lattice pairs. All entries use zero experiment--theory cross-covariance. A joint analysis using common light-lepton data in the theory and experiment would need their shared covariance.

\begin{table}[t]
\caption{Effect of alternative SM inputs on the two-dimensional discrepancy and on the fitted vector multiplier. Both mixed rows pair different sea-quark contents across the two channels. These predictions have overlapping inputs and are compared individually.}\label{tab:theory}
\centering\small\begin{tabular}{lrrrr}
\toprule
Reference & $Z_{\rm nom}$ & $\hat\kappa_{\rm nom}$ & $Z_{\rm aug}$ & $\hat\kappa_{\rm aug}$\\
\midrule
HFLAV & 3.73 & 1.136 & 2.00 & 1.064\\
Joint HQET & 4.75 & 1.157 & 3.08 & 1.085\\
FLAG $2+1$ & 3.47 & 1.125 & 1.78 & 1.054\\
FLAG mixed & 2.31 & 1.108 & 1.38 & 1.038\\
HPQCD mixed & 2.35 & 1.113 & 1.37 & 1.043\\
\bottomrule
\end{tabular}

\end{table}

The absolute SM discrepancy varies considerably across Table~\ref{tab:theory}. With the correlated HQET input, adding the preliminary tag lowers the fitted normalization from 1.157 to 1.085. With the $2+1$ FLAG inputs it falls from 1.125 to 1.054. The signed marginal $D^*$ pull in the augmented sample is $+0.74$ with the HFLAV reference, $+0.35$ with the $2+1$ input and $-0.73$ with the mixed FLAG input. The geometric tag contrast in Eq.~\eqref{eq:contrast} is independent of all these choices. Discriminating scalar or tensor interactions would require information on helicity or differential spectra and the corresponding efficiency response~\cite{Alonso2016,Ligeti2017,HAMMER2020,Fedele2023}. The public three-dimensional HFLAV combination with $P_\tau(D^*)$ gives a natural additional observable for that purpose~\cite{HFLAV2026}.

\section{Unresolved dispersion and confidence regions}\label{sec:disp}
The fixed-covariance fits assume that the published experimental errors describe all the scatter in the measurements. We examine how much the constraint on the charged current depends on this assumption. For scalar observation $i$, let $h_i$ be the HFLAV SM central value for the corresponding channel. Here $h_i$ is a fixed unit of scale. An extra Gaussian offset with fractional standard deviation $\tau$ changes the covariance to
\begin{equation}
 V_\tau=V+\tau^2 K,\qquad \tau\geq0.
 \label{eq:offset}
\end{equation}
We consider two assignments. Independent offsets attach one displacement to each measured ratio, giving $K_{ij}=\delta_{ij}h_i^2$. Shared offsets attach one displacement to each collaboration and observable, giving $K_{ij}=h_i h_j$ when the collaboration and observable coincide and zero otherwise. The second model has eight independent offsets, one per collaboration in each of the two channels. All previously reported covariances remain in $V$. Both assignments are sensitivity models for unresolved experimental effects.

Write $\muh_\tau,C_\tau,Q_\tau$ for the estimator, its covariance and the minimized common-rate residual obtained with $V_\tau$. The profiled Gaussian likelihood gives
\begin{equation}
 F(\tau)=\log\det V_\tau+Q_\tau,\qquad
 T=F(0)-\min_{\tau\geq0}F(\tau).
 \label{eq:profile}
\end{equation}
We calibrate $T$ at the boundary $\tau=0$ by simulation. For independent offsets, the nominal and augmented grid minima are $\hat\tau=0.0425$ and $0.1070$. The corresponding shared-offset estimates are 0 and 0.0335. Table~\ref{tab:cal} shows the probabilities for a likelihood improvement at least as large as observed. The independent offsets can reduce the difference between the two tag measurements. The shared offsets cancel in that difference, since both tags belong to BaBar. Their likelihood improvement has probability 0.113 in the augmented fit, even though its separate within-collaboration residual has probability 0.00776.

\begin{table}[t]
\caption{Calibrated probabilities. The first two columns of probabilities test the largest predictive discrepancy across collaborations or across individual analyses (\appref{app:checks}). The last two test for extra dispersion with independent or shared offsets. Each probability refers to its own test.}\label{tab:cal}
\centering\small\setlength{\tabcolsep}{4pt}\begin{tabular}{lrrrr}
\toprule
Sample & Collab. & Analysis & Indep. & Shared\\
\midrule
Nominal & 0.1235 & 0.2807 & 0.1978 & 1.0000\\
Augmented & $5.21\times10^{-4}$ & 0.0040 & $4.04\times10^{-4}$ & 0.1128\\
\bottomrule
\end{tabular}

\end{table}

\subsection{Confidence sets with unknown dispersion}
Estimating $\tau$ and using the fitted covariance as if it were known would omit uncertainty in the noise scale. Instead, we invert two independent tests. At the true $\tau$, the rate-plane statistic
\begin{equation}
 H_\tau(\vmu)=(\muh_\tau-\vmu)\trans C_\tau^{-1}(\muh_\tau-\vmu)
 \label{eq:Hpivot}
\end{equation}
has a $\chi^2_2$ distribution. For the vector hypothesis the corresponding statistic is $G_\tau(\kappa)$, obtained from Eq.~\eqref{eq:vector} using $\muh_\tau$ and $C_\tau$. At the true $\kappa$ it also follows $\chi^2_2$, including the independent auxiliary theory uncertainty.

To constrain $\tau$ we choose a residual that is sensitive to the proposed offsets. For independent offsets take $W_\tau=Q_\tau$ with $\nu=n-2$. For shared offsets the matrix $K$ can be written as $BMB\trans$, with $M$ diagonal and positive. Every within-collaboration contrast is then free of the added offsets. In particular $\Qwithin$, defined by Eq.~\eqref{eq:within}, is the same at every $\tau$. We use
\begin{equation}
 W_\tau=Q_\tau-\Qwithin,\qquad \nu=6
 \label{eq:sharedpivot}
\end{equation}
for the shared model. This retains precisely the six contrasts comparing the four collaborations. In both assignments $W_\tau\sim\chi^2_\nu$ at the true $\tau$, independently of the fitted mean and the theory input. One can see why subtracting $\Qwithin$ matters by sending the shared variance to infinity. The total residual tends to 7.717 or 25.477 in the two samples. Both limits lie inside their respective central 97.5\% acceptance ranges for the total residual. Using that residual alone would provide no finite upper limit on shared dispersion in either sample.

Let $q_{\nu,p}$ denote a chi-square quantile. The accepted scale set and the projected constraint on the multiplier are
\begin{align}
 I_\tau&=\{t\geq0:q_{\nu,.0125}\leq W_t\leq q_{\nu,.9875}\},\nonumber\\
 \mathcal C_\kappa&=\bigcup_{t\in I_\tau}\{k\geq0:G_t(k)\leq q_{2,.975}\}.
 \label{eq:projection}
\end{align}
The analogous rate region uses $H_t$ in the union. At the true parameter values both tests accept independently with probability $0.975^2=0.950625$. Projecting can only increase coverage. This is a finite-sample statement conditional on the specified Gaussian covariance family. For the fixed-covariance comparison we invert $G_0(k)\leq q_{2,.95}$, without a residual test.

\begin{table}[t]
\caption{Fractional dispersion intervals and projected constraints on the common rate multiplier for the HFLAV SM input. Fixed-covariance intervals invert a 95\% two-rate test. The other intervals have at least 95.06\% coverage under their indicated covariance model.}\label{tab:proj}
\centering\small\setlength{\tabcolsep}{3.4pt}\begin{tabular}{llcc}
\toprule
Sample & Offsets & $I_\tau$ & $\kappa$\\
\midrule
Nominal & Fixed & 0 & $[1.060,1.214]$\\
 & Independent & $[0.0000,0.2503]$ & $[0.979,1.359]$\\
 & Shared & $[0.0000,0.4037]$ & $[0.802,1.604]$\\
Augmented & Fixed & 0 & $[1.001,1.130]$\\
 & Independent & $[0.0123,0.2478]$ & $[0.966,1.318]$\\
 & Shared & $[0.0000,0.3017]$ & $[0.810,1.412]$\\
\bottomrule
\end{tabular}

\end{table}

\begin{figure*}[t]
\centering\includegraphics[width=.86\textwidth]{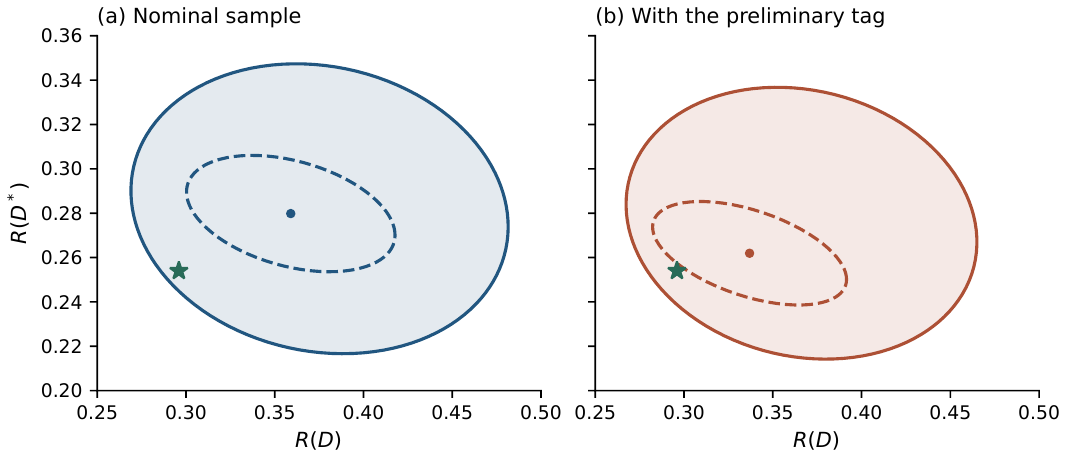}
\caption{Joint experimental regions for $R(D)$ and $R(D^*)$ before and after inclusion of the preliminary BaBar pair. The solid boundary projects over independent offsets using Eq.~\eqref{eq:projection} with $H_t$. Dashed ellipses assume the quoted experimental covariance. Stars mark the central HFLAV SM rates.}\label{fig:proj}
\end{figure*}

For the augmented sample the lower edge of the fixed-covariance interval is 1.0011, very close to the SM value $\kappa=1$. Both projected intervals include unity (Table~\ref{tab:proj}). With independent offsets, the nominal rate-plane projection spans $[0.2690,0.4815]$ in $R(D)$ and $[0.2166,0.3474]$ in $R(D^*)$. With the new tag the ranges become $[0.2673,0.4650]$ and $[0.2142,0.3368]$. These are coordinate projections of a joint region. Figure~\ref{fig:proj} shows its shape and the position of the SM central point. Its membership is a statement about the rate plane. The intervals for $\kappa$ also propagate the errors in the theory reference.

\section{Conclusions}\label{sec:conclusions}
The preliminary BaBar measurement changes two aspects of the $R(D)$ and $R(D^*)$ combination at once. It lowers both fitted rates, bringing their average closer to the SM, and it makes the two BaBar determinations harder to reconcile. The public combinations had already revealed both effects. Using their full experimental covariance, we can isolate the discrepancy between the tags and ask how far the present errors allow it to move.

The tag difference contributes 18.00 of the 33.41 residual chi-square units in the augmented combination. Once this difference is isolated, the remaining within-collaboration contrasts give $p=0.59$, and the comparison between collaborations gives $p=0.24$. The usual local probability for the two tags is $1.24\times10^{-4}$, close to the value quoted by BaBar. The correlation bound answers a different experimental question. With independent statistical samples and the reported marginal errors held fixed, even the most favorable allowed systematic cross-covariance raises that probability only to $2.02\times10^{-3}$ or $2.15\times10^{-3}$, depending on the within-tag statistical correlation. A revision of a central value or of a marginal uncertainty could have a larger effect.

For a left-handed vector current the two rates move together. Keeping all other experiments fixed, the hadronic tag alone favors a $13.6\%$ enhancement and the semileptonic tag alone favors $4.4\%$. Including both gives $6.4\%$. The residual distance from the vector line is almost the same in all three fits. The choice of tag thus matters chiefly for the magnitude of the fitted interaction. A correlated HQET prediction gives the same direction of change, even though its absolute SM discrepancy is larger.

How tightly the rates constrain this interaction depends on which experimental uncertainties one is prepared to allow. For the augmented sample the fixed-covariance interval for the common multiplier is $[1.001,1.130]$. Allowing an unknown dispersion gives $[0.966,1.318]$ for independent offsets and $[0.810,1.412]$ for offsets shared within a collaboration. Both admit the SM value of one. A shared shift can broaden the inferred physical rates but cancels exactly when one BaBar tag is subtracted from the other. When the final BaBar analysis becomes available, its two central values, marginal errors and cross-tag covariance will allow these two questions to be revisited separately.

\section*{Data and code availability}
The data and code are not publicly available. They are available from the authors upon reasonable request.

\section*{ACKNOWLEDGMENTS}
A.C. and G.P. acknowledge partial financial support
from MUR and INFN, Sezione di Napoli, Gruppo
collegato di Salerno, within the Research
Project QGSKY.  

\appendix
\ifdefined\BuildPRD\else
  \renewcommand{\theHequation}{appendix.\Alph{section}.\arabic{equation}}
\fi
\section{Orthogonality and the extremal covariance}\label{app:proof}
Write $V=RR\trans$, put $z=R^{-1}y$, and let $P_A$ and $P_B$ project onto the column spaces of $R^{-1}A$ and $R^{-1}B$. Let $P_d$ project onto the row space of $LR$. The identity $(LR)(R^{-1}B)=0$ implies $P_d P_B=0$. Since $P_AP_B=P_A$, the three orthogonal projectors
\begin{equation}
 P_d,\qquad I-P_B-P_d,\qquad P_B-P_A
\end{equation}
sum to $I-P_A$ and annihilate the common mean. Their ranks are 2, $n-10$ and 6. Their squared projected lengths reproduce Table~\ref{tab:split} for $n=19$. The same nested-projection argument at $V_\tau$ proves Eq.~\eqref{eq:sharedpivot}. Invariance of $\Qwithin$ also follows by writing it as the quadratic form for any full set of contrasts $L_B$ with $L_B B=0$, since $L_B V_\tau L_B\trans=L_B V L_B\trans$.

Table~\ref{tab:blocks} lists the four marginal covariance blocks that enter the calculation. The tag bound can therefore be reproduced from the two measured differences and four small matrices.

\begin{table}[t]
\caption{BaBar marginal covariance entries, multiplied by $10^4$, in $(R(D),R(D^*))$ order. The alternative statistical correlation $-0.92$ changes the off-diagonal entry in the second row to $-12.5488$.}\label{tab:blocks}
\centering\small\setlength{\tabcolsep}{4pt}\begin{tabular}{lrrr}
\toprule
Tag and source & 11 & 12 & 22\\
\midrule
Hadronic, statistical & 33.6400 & $-6.2640$ & 5.7600\\
Semileptonic, statistical & 38.4400 & $-12.8216$ & 4.8400\\
Hadronic, systematic & 18.1190 & $-0.5215$ & 3.3695\\
Semileptonic, systematic & 3.4277 & $-0.4219$ & 1.2555\\
\bottomrule
\end{tabular}

\end{table}

For a nonzero two-vector $w$, the largest allowed variance for its tag difference is
\begin{align}
 v(w)&=w\trans(T_a+T_b)w\nonumber\\
 &\quad+\left(\sqrt{w\trans S_a w}+\sqrt{w\trans S_b w}\right)^2.
 \label{eq:v}
\end{align}
Positive semidefiniteness in Eq.~\eqref{eq:psd} bounds $|w\trans X w|$ by the geometric mean of the two marginal systematic variances. It follows from Cauchy--Schwarz that for every feasible $X$
\begin{equation}
 d\trans D(X)^{-1}d\;\geq\;\max_{w\ne0}\frac{(w\trans d)^2}{v(w)}.
 \label{eq:lower}
\end{equation}
The right-hand side can be evaluated on the unit circle. For a maximizing direction take
\begin{equation}
 X_*=-\frac{(S_aw)(S_bw)\trans}
 {\sqrt{(w\trans S_aw)(w\trans S_bw)}}.
 \label{eq:witness}
\end{equation}
This matrix is feasible because its whitened form is a rank-one contraction. It attains the largest variance along $w$. For both statistical correlations in the text, direct inversion of $D(X_*)$ agrees with the directional lower bound to better than $10^{-9}$ in the statistic. A feasible value and a lower bound coincide to this precision, certifying the reported global minimum. The two maximizing covariance matrices are included in the numerical release. They apply to the marginal two-tag test. Additional constraints from a full experimental covariance model may further restrict the admissible set.

\section{Group selection and covariance checks}\label{app:checks}
\ifdefined\BuildPRD\else\setcounter{equation}{0}\fi
To compare a group $g$ against the remaining measurements $r$, let $U_r=C_r A_r\trans V_{rr}^{-1}$ be the GLS weight matrix in the retained fit. In data order $(g,r)$ form $L_g=(I,-A_g U_r)$. Then $L_g A=0$ and the predictive quadratic form is
\begin{equation}
 T_g=(L_gy)\trans (L_g V L_g\trans)^{-1}L_g y.
\end{equation}
It has $n_g$ degrees of freedom at fixed $V$, including the correlations between the retained and omitted data. To account for choosing the most discrepant group, we repeat the maximum of $-\log p_g$ in $10^6$ common-mean Gaussian simulations. We calibrate the four collaborations and the individual analyses as separate families. For the augmented sample BaBar has the largest collaboration discrepancy. The family probability is $5.21\times10^{-4}$ with a Monte Carlo standard error of $2.28\times10^{-5}$. This question compares an entire collaboration with a fit to the rest of the data and differs from the direct tag contrast in Table~\ref{tab:split}.

For each dispersion calculation we use $5\times10^5$ simulated Gaussian vectors and the same grid of 1001 points on $0\leq\tau\leq0.5$ for data and simulations. We calculate tail probabilities as $(k+1)/(N+1)$ for $k$ exceedances out of $N$. The independent-offset augmented result has 201 exceedances and Monte Carlo standard error $2.84\times10^{-5}$. The observed profile minima were also refined in a continuous search.

As cross-checks, we remove the reported between-analysis covariance blocks, change the preliminary tag's within-pair statistical correlation from $-0.94$ to $-0.92$, and apply both changes together. Across the baseline and these three alternatives the augmented collaboration-family probability ranges from 0.00052 to 0.00112. The analysis-family probability spans 0.00399 to 0.00811. The independent-offset dispersion test gives 0.00040 to 0.00078 and the shared-offset test gives 0.113 to 0.176. These alternatives probe specified assumptions in the full combination, separate from the unrestricted two-tag calculation in \appref{app:proof}.

Finally, one can correlate the extra displacements of $R(D)$ and $R(D^*)$ within an analysis by $\eta$, keeping offsets in distinct analyses independent. For $\eta=-1,-0.5,0,0.5,1$ the augmented dispersion probabilities are respectively $0.0173$, $0.00109$, $0.000404$, $0.000234$ and $0.000234$. Their ordering reflects the direction of the tag shifts. Positive correlation makes a simultaneous increase of both rates easier to accommodate. The sensitivity scenarios are reported separately because they represent different physical assumptions about the experimental errors.

\ifdefined\BuildPRD
  \bibliographystyle{apsrev4-2}
\else
  \bibliographystyle{unsrtnat}
\fi
\bibliography{references}
\end{document}